\pdfoutput=1
\documentclass{article}

\usepackage{arxiv}

\usepackage[utf8]{inputenc}
\usepackage[T1]{fontenc}
\usepackage{amsmath,amssymb,amsfonts}
\usepackage{graphicx}
\usepackage{booktabs}
\usepackage{makecell}
\usepackage{pifont}
\usepackage{microtype}
\usepackage[numbers,sort&compress]{natbib}
\usepackage{etoolbox}
\usepackage[hidelinks]{hyperref}

\makeatletter
\patchcmd{\@maketitle}{\vskip 0.4in \@minus 0.1in \center{\@date}   \vskip 0.2in}{\vskip 0.25in}{}{}
\makeatother
\newenvironment{widefigure}[1][!t]{\begin{figure}[#1]}{\end{figure}}
\newenvironment{widetable}[1][!t]{\begin{table}[#1]}{\end{table}}
\newcommand{\tablefontsize}{\small}
\newsavebox{\pwtbox}
\newcommand{\fittable}[1]{\sbox{\pwtbox}{#1}\ifdim\wd\pwtbox>\textwidth\resizebox{\textwidth}{!}{\usebox{\pwtbox}}\else\usebox{\pwtbox}\fi}
\newcommand{\code}[1]{\texttt{#1}}
\newcommand{\subhead}[1]{\noindent\textbf{#1}\ }
\DeclareRobustCommand{\cnum}[1]{\ding{\numexpr181+#1\relax}}
\title{LogPoseCC: Cost-Efficient Concurrency Control Synthesis via Early Candidate Selection}
\date{}

\author{%
  Yusuke Miyazaki \\
  Keio University \\
  Japan \\
  \texttt{miyayu@keio.jp} \\
  \And
  Hideyuki Kawashima \\
  Keio University \\
  Japan \\
  \texttt{river@sfc.keio.ac.jp} \\
}

\renewcommand{\shorttitle}{LogPoseCC: Cost-Efficient Concurrency Control Synthesis}

\hypersetup{
  pdftitle={LogPoseCC: Cost-Efficient Concurrency Control Synthesis via Early Candidate Selection},
  pdfauthor={Yusuke Miyazaki, Hideyuki Kawashima},
  pdfsubject={cs.DB},
  pdfkeywords={concurrency control, LLM-driven synthesis, evolutionary code optimization, performance profiling, interactive demonstration},
}

\begin{document}

\maketitle
\setlength{\emergencystretch}{1.5em}

\begin{abstract}
Large language models enable automatic synthesis of bespoke concurrency control (CC) protocols tailored to specific workloads. Recent work, HakiCC, pairs multi-agent protocol design and serializability verification (Stage~1) with evolutionary optimization (Stage~2), yet running 1,000 iterations uniformly per candidate causes Stage~2 to consume over 96\% of total API cost and nearly 98\% of compute time. Analyzing full Stage~2 trajectories, we show that under serializability and invariant checks, localized diff mutations do not alter core protocol paradigms: performance ceilings are largely set by the Stage~1 architecture, while Stage~2 splits into rapid \emph{early de-noising} of implementation defects followed by diminishing-returns \emph{intra-architecture micro-tuning}. We therefore propose \textbf{LogPoseCC}, pairing 6-metric full-lifecycle latency profiling with a 50-iteration warm-up to strip implementation noise and focus the remaining budget on the single most promising architecture. On 48-core TPC-C and AuctionMark benchmarks, LogPoseCC cuts HakiCC's Stage~2 API cost and compute time by \textbf{${\sim}$74\%} while retaining \textbf{96\%} of its throughput---and surpassing it by \textbf{up to 13\%} under TPC-C hotspots. On HakiCC's 1,000-iteration Stage~2 trajectories, evolving only the fastest initial candidate finishes \textbf{18\%} below the top candidate on average, whereas at 50 iterations LogPoseCC selects candidates finishing within \textbf{0.5\%}, positioning it as a fast evaluator for Stage~1 exploration. Our interactive demonstration lets attendees explore Stage~2 trajectories and candidate selection, 6-metric bottleneck diagnostics with LLM Java diffs, live 48-thread JVM benchmarks, and precedence-graph serializability verification.\looseness=-1
\end{abstract}


\section{Introduction}

Concurrency control (CC) governs concurrent data access in online transaction processing (OLTP) systems, guaranteeing conflict-serializability while maximizing throughput~\cite{bernstein1987concurrency,yu2014staring}. Although CC protocols specialized to an application's contention structure can substantially outperform generic Two-Phase Locking (2PL)~\cite{bernstein1987concurrency} or Optimistic Concurrency Control (OCC)~\cite{kung1981optimistic}, designing correct bespoke protocols requires deep expertise. Building on LLM-driven algorithm and database synthesis~\cite{novikov2025alphaevolve,cheng2026aidriven}, \textbf{HakiCC}~\cite{habibi2026hakicc} automates this via a two-stage pipeline: Stage~1 uses a multi-agent loop to design candidate protocols $\{P_0^{(i)}\}_{i=1}^N$ passing trace-based serializability checks from a workload specification, and Stage~2 uses OpenEvolve~\cite{sharma2025openevolve} to refine each candidate over $T = 1{,}000$ iterations.

However, reproducing and profiling this pipeline at full scale reveals an \textbf{extreme skew in resource and API budget allocation}. Across TPC-C and AuctionMark ($N = 5$ candidates per workload, 10 total), Stage~1 completes in ${\sim}$\$16, whereas Stage~2 consumes \textbf{${\sim}$\$408 ($>$96\% of total API cost)} and \textbf{232 hours (${\sim}$98\% of total compute time)} on a dedicated 48-core server. Although a practitioner deploys only the single fastest protocol $P^*$ per application, the pipeline spends evolutionary budget uniformly on every candidate.

Inspecting all 10 evolutionary trajectories under the pipeline's verification checks reveals why low-ceiling candidates never catch up: localized diff mutations cannot reorganize a protocol's core concurrency paradigm, so \textbf{final performance ceilings are largely determined by how well the Stage~1 architecture matches the target workload}. Rather than discovering new algorithms, Stage~2 operates in two regimes: (i)~\emph{early de-noising}, stripping acute Stage~1 defects (e.g., coarse locks, linear scans) within the first 5\% of budget, and (ii)~\emph{micro-tuning}, polishing data structures and lock granularity within the same architectural family. Spending 1,000 iterations on low-ceiling architectures is thus structurally wasteful.

Yet on Stage~2 trajectories, evolving only the fastest initial candidate finishes \textbf{18\%} below the 1,000-iteration leader on average because \emph{implementation masking} obscures Stage~1 ceilings. Moreover, during warm-up, HakiCC's 3-metric feedback (\code{read}, \code{write}, \code{commit}) leaves bottlenecks in \code{begin()} and \code{rollback()} in a blind spot. We therefore propose \textbf{LogPoseCC}, exposing a \textbf{6-metric full-lifecycle profile} over a $k = 50$ warm-up across all candidates to select the fastest verified mutant and evolve it for $T - k = 950$ iterations from its checkpoint.

\begin{widefigure}[!t]
  \centering
  \includegraphics[width=\textwidth]{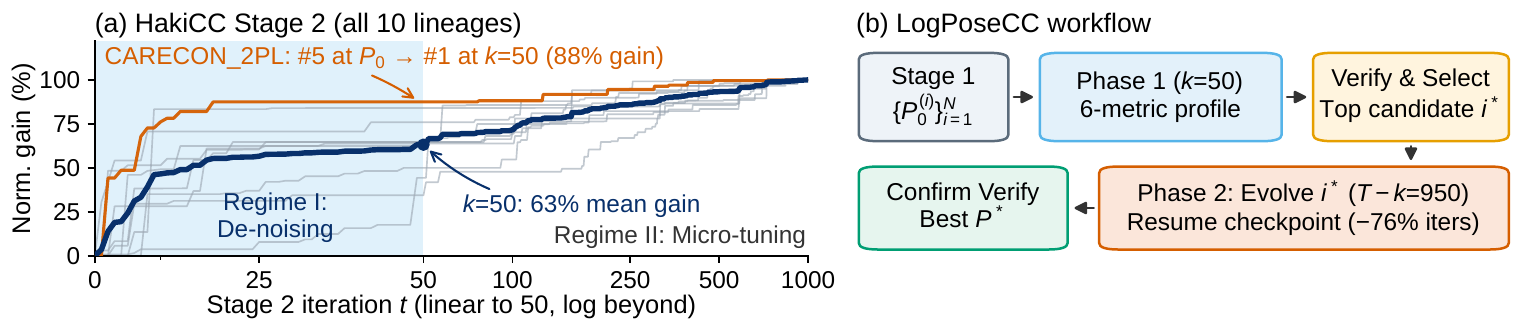}
  \caption{(a)~HakiCC Stage~2 ($T = 1{,}000$ per candidate): normalized running-best throughput gain across all 10 verified lineages (thin; rank-inverting \code{CARECON\_2PL} highlighted) and their mean (bold), motivating candidate selection at $k = 50$. (b)~LogPoseCC workflow: 6-metric warm-up across all candidates, verification-gated selection, and checkpoint-continuous evolution of candidate $i^*$.}
  \label{fig:motivation}
\end{widefigure}

Beyond cost, LLM-driven CC evolution typically runs as an opaque multi-day batch job, obscuring how profiling signals, code diffs, and serializability checks interact. Alongside LogPoseCC---cutting Stage~2 cost and time by \textbf{${\sim}$74\%} while retaining \textbf{96\%} mean throughput and surpassing HakiCC under hotspot contention---we demonstrate an \textbf{interactive synthesis workbench} that opens this loop for live inspection and benchmarking (Section~\ref{sec:demo}).

\section{Empirical Motivation and Selection Design}

\subhead{Two-Stage Synthesis and Persistent Ceilings.} Each Stage~1 seed $P_0$ subclasses \code{ConcurrencyControl} (\code{begin}, \code{read}, \code{write}, \code{commit}, \code{rollback}) and passes trace-based conflict-serializability (precedence-graph cycle detection)~\cite{habibi2026hakicc} and workload-invariant checks. Stage~2 evolves $P_0$ in OpenEvolve~\cite{sharma2025openevolve} (3 islands, $10 \times 10$ MAP-Elites archive~\cite{mouret2015mapelites}) via localized SEARCH/REPLACE diffs across 17 concurrent scenarios (10 TPC-C, 4 AuctionMark, 3 synthetic) under $\text{score} = 0.5 \cdot \text{correctness} + 0.5 \cdot \hat{T}$, where $\hat{T}$ weights normalized throughput on the optimized workload $2\times$ higher than on the remaining scenarios. Because any non-serializable or stalled scenario penalizes \code{correctness}, localized diffs select against cross-paradigm rewrites, leaving persistent ceiling gaps after 1,000 iterations: on AuctionMark, Silo-style~\cite{tu2013silo} \code{BROADCAST\_SILO} reaches 6.4M TPS whereas 2PL-based \code{UPGRADE\_MV2PL} plateaus at 3.3M TPS (\textbf{${\sim}$2$\times$}). Meanwhile, across all 10 trajectories (\textbf{Fig.~\ref{fig:motivation}a}), the first $k = 50$ iterations (\textbf{5\%} of budget) unlock \textbf{63\%} of the 1,000-iteration throughput gain on average (up to \textbf{88\%}), dividing Stage~2 into steep \textbf{Regime~I (De-noising)} and gradual \textbf{Regime~II (Micro-tuning)}.

\subhead{Implementation Masking and Partial-Profiling Blind Spots.} Because Regime~I strips large initial defects, strong architectures can be masked at $P_0$. On TPC-C, \code{CARECON\_2PL} runs optimistically with No-Wait locks first, learns contended keys on abort, and pre-acquires ordered blocking locks in \code{begin()} on retry. It ranked \textbf{last at $P_0$ (85K TPS)}, yet surged in Stage~2 (\textbf{Fig.~\ref{fig:motivation}a}) to finish within 1\% of the Stage~2 trajectory leader---impossible to predict from $P_0$ alone. Its low $P_0$ throughput stemmed from fair-lock convoying during \code{begin()} pre-acquisition and shared-to-exclusive upgrade aborts: at $P_0$, \textbf{\code{begin()} consumed 1,033~$\mu$s (92\% of per-attempt method time)}, whereas HakiCC profiles only \code{readUs}, \code{writeUs}, and \code{commitUs} (72~$\mu$s total), hiding \code{begin()} and \code{rollback()}~costs.

\subhead{Full-Lifecycle Profiling and Early Candidate Selection.} LogPoseCC extends the Java engine and evaluator with \textbf{six latency metrics ($\mu$s)} alongside \code{TPS} and \code{abortRate\%}: five per-attempt mean durations---\code{beginUs} (initialization, timestamping, lock pre-acquisition), \code{readUs}, \code{writeUs}, \code{commitUs} (validation, write installation, lock release), and \code{rollbackUs} (undo, lock release, waiter notification)---plus \code{committedLatencyUs}, mean end-to-end latency per committed transaction including retries. Paired with prompt diagnostic rules (e.g., Rule~1: high \code{beginUs} under low contention flags global synchronization or pre-acquire convoying; Rule~3: \code{committedLatencyUs} far exceeding method sums flags abort/retry storms), this adds \textbf{${\sim}$530 input tokens/iteration ($<$2\%)}. Given $N$ seeds $\{P_0^{(i)}\}_{i=1}^N$, LogPoseCC runs three steps (\textbf{Fig.~\ref{fig:motivation}b}): (1)~\textbf{Phase~1 (Warm-up)} evolves each candidate $i$ for $k \ll T$ iterations with 6-metric profiling and saves \code{checkpoint\_k}. (2)~\textbf{Verification-Gated Selection} retains mutants passing all 17 scenario checks during warm-up, takes each candidate's fastest verified mutant $P_k^{(i)}$, and picks $i^* = \arg\max_i \text{TPS}(P_k^{(i)})$ on the optimized workload. (3)~\textbf{Phase~2 (Focused Optimization)} restores \code{checkpoint\_k} of $i^*$---preserving its 3-island population, MAP-Elites archive, and cached profiles---for $T - k$ iterations before long-trace confirmation (4 random seeds $\times$ 17 scenarios $\times$ 3~s) returns $P^*$, cutting Stage~2 iterations from $N T$ to $N k + (T - k)$.

\begin{widefigure}[!t]
  \centering
  \includegraphics[width=\textwidth]{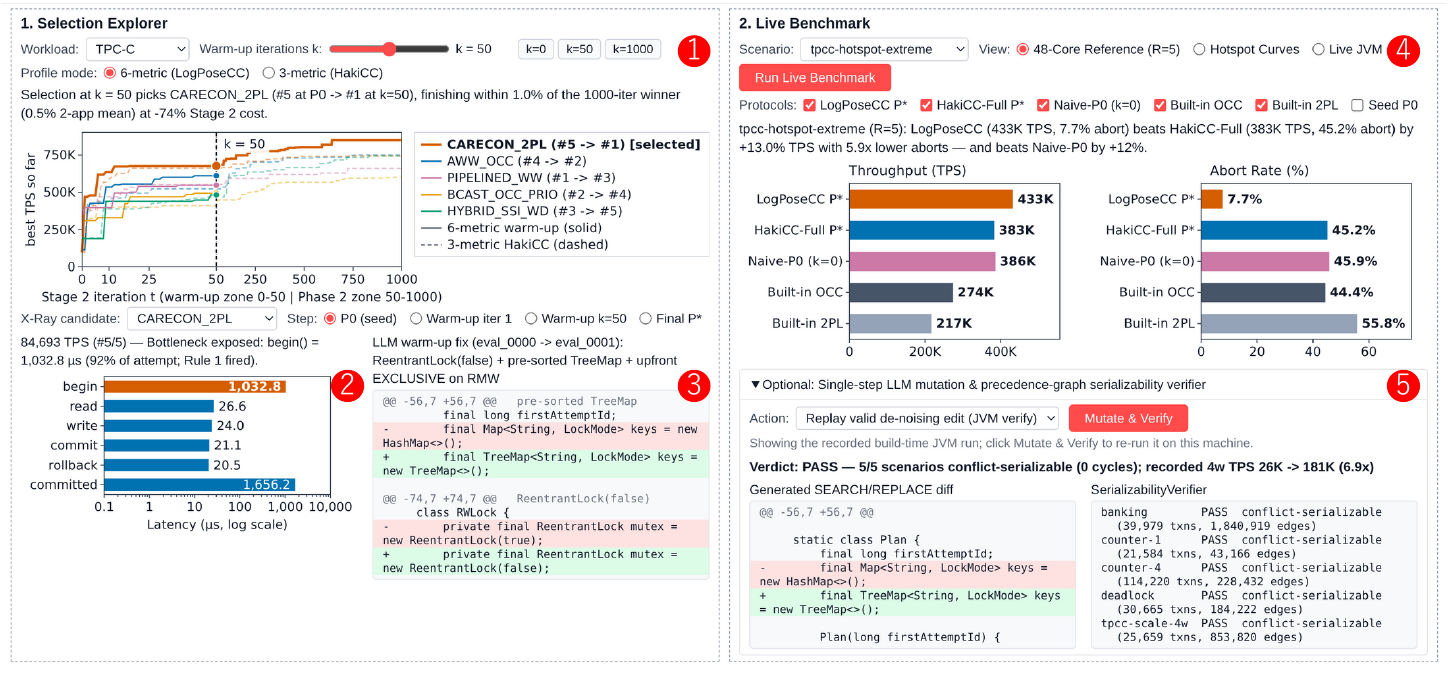}
  \caption{LogPoseCC interactive demonstration workbench (split view). Left (\code{1.~Selection Explorer}): \cnum{1}~warm-up horizon slider $k$ and 5-lineage trajectory plot, \cnum{2}~6-metric vs.\ 3-metric bottleneck diagnostics (\code{X-Ray}), and \cnum{3}~LLM Java diff viewer. Right (\code{2.~Live Benchmark}): \cnum{4}~48-core reference and live JVM contention arena, and \cnum{5}~single-step LLM mutation and precedence-graph serializability verifier.}
  \label{fig:demo}
\end{widefigure}

\section{Workbench Architecture and Demo Scenarios}\label{sec:demo}

\subhead{Architecture and GUI Overview (\textbf{Fig.~\ref{fig:demo}}).} To make 6-metric diagnostics, early candidate selection, and serializability checks directly inspectable, our workbench wraps the synthesis artifacts and Java engine (\code{hakicc-engine-all.jar}, OpenJDK~17) in an offline-capable Flask server and zero-dependency single-page UI pre-loading all 10 trajectories, 48-core 6-metric profiles, and Java diffs. It offers two views---\code{1.~Selection Explorer} (\cnum{1}--\cnum{3}) and \code{2.~Live Benchmark} (\cnum{4}, \cnum{5})---shown as tabs or side-by-side.

\subhead{Scenario 1: Warm-Up Horizon and Rank Inversion (\cnum{1}).} Attendees switch between \code{TPC-C} and \code{AuctionMark}, drag the dual-zone slider across $k \in [0, 1{,}000]$, and toggle \code{6-metric (LogPoseCC)} against \code{3-metric (HakiCC)}. At \code{k=0}, the explorer selects the fastest $P_0$ seeds (\code{PIPELINED\_WW} on TPC-C, \code{ADAPTIVE\_TLAP\_OCC} on AuctionMark), both plateauing well below the Stage~2 trajectory leaders. Dragging to \code{k=50} in \code{6-metric} mode reveals steep Regime~I rank inversions: \code{CARECON\_2PL} surges from \code{\#5} to \code{\#1} on TPC-C and \code{BROADCAST\_SILO} from \code{\#2} to \code{\#1} on AuctionMark. Switching to \code{3-metric} at \code{k=50} on AuctionMark instead misses \code{BROADCAST\_SILO}.

\subhead{Scenario 2: Bottleneck Diagnostics and LLM Fixes (\cnum{2}, \cnum{3}).} Attendees select \code{CARECON\_2PL} (or \code{BROADCAST\_SILO}, \code{BCAST\_OCC\_PRIO}) and step across \code{P0 (seed)}, \code{Warm-up iter 1}, \code{Warm-up k=50}, and \code{Final P*}. For \code{CARECON\_2PL} at $P_0$, toggling \code{3-metric} vs.\ \code{6-metric} (\cnum{2}) contrasts HakiCC's unmeasured \code{begin}, \code{rollback}, and \code{committed} fields (no rule fired) against LogPoseCC's Rule~1 alert on \code{begin()}. In the adjacent diff viewer (\cnum{3}), the \code{iter 1} LLM edit adopts non-fair \code{ReentrantLock(false)}, pre-sorted \code{TreeMap} keys, and upfront \code{EXCLUSIVE} locks on read-modify-write keys, lifting warm-up throughput to 471K TPS in one edit.

\subhead{Scenario 3: Live Contention Arena and Verified Mutation (\cnum{4}, \cnum{5}).} In \code{2.~Live Benchmark}, attendees pick any of the 14 OLTP scenarios, inspect 48-core reference bars (\cnum{4}) or \code{Hotspot Curves}, and click \code{Run Live Benchmark} to stream live 48-thread JVM throughput and abort rates. Opening the verifier drawer (\cnum{5}), attendees run \code{Mutate \& Verify} in two modes: (i)~replaying the recorded \code{iter 1} de-noising edit on the live JVM (\code{PASS} across all 5 verification scenarios with zero precedence-graph cycles), and (ii)~generating and verifying a live \code{gemini-3.8-flash} mutation via \code{SerializabilityVerifier}.

\section{Experimental Evaluation}

\begin{widetable}[!t]
  \centering
  \caption{Stage~2 budget and final re-measured throughput ($\pm$ std., $R=5$; vs.\ OCC).}
  \label{tab:main}
  \tablefontsize
  \setlength{\tabcolsep}{5.5pt}
  \fittable{%
  \settowidth{\dimen0}{($-$43\%)}%
  \newcommand{\vsocc}[1]{\hspace{0.3em}\makebox[\dimen0][r]{(#1)}}%
  \begin{tabular}{@{}lrrrrr@{}}
    \toprule
    Method & \makecell[r]{Stage~2 Iters/app\\(Total)} & \makecell[r]{Stage~2\\API Cost} & \makecell[r]{Stage~2\\Time} & \makecell[r]{TPC-C (K TPS)\\(vs.\ OCC)} & \makecell[r]{AuctionMark (M TPS)\\(vs.\ OCC)} \\
    \midrule
    \textbf{HakiCC-Full} (Best $P^*$) & 5,000 (10,000) & \$408 & 232 h & 652 $\pm$ 8 \vsocc{$+$61\%} & 6.44 $\pm$ 0.13 \vsocc{$+$12\%} \\
    \textbf{LogPoseCC} (Ours, $k=50$) & 1,200 (2,400) & \$106 & 61 h & 636 $\pm$ 7 \vsocc{$+$57\%} & 6.12 $\pm$ 0.12 \vsocc{$+$6\%} \\
    \textbf{Uniform-240} (Equal Iters) & 1,200 (2,400) & \$94 & 55 h & 578 $\pm$ 6 \vsocc{$+$43\%} & 5.81 $\pm$ 0.14 \vsocc{$+$1\%} \\
    \textbf{Naive-P0} ($k=0$ Selection) & 1,000 (2,000) & \$83 & 44 h & 541 $\pm$ 12 \vsocc{$+$34\%} & 4.73 $\pm$ 0.08 \vsocc{$-$18\%} \\
    \textbf{Stage~1 $P_0$} (Top Seed) & 0 (0) & --- & --- & 308 $\pm$ 4 \vsocc{$-$24\%} & 3.30 $\pm$ 0.07 \vsocc{$-$43\%} \\
    \textbf{OCC / 2PL} (Built-in) & --- & --- & --- & 405 / 360 & 5.75 / 3.04 \\
    \bottomrule
  \end{tabular}}
\end{widetable}

\begin{widefigure}[!t]
  \centering
  \includegraphics[width=\textwidth]{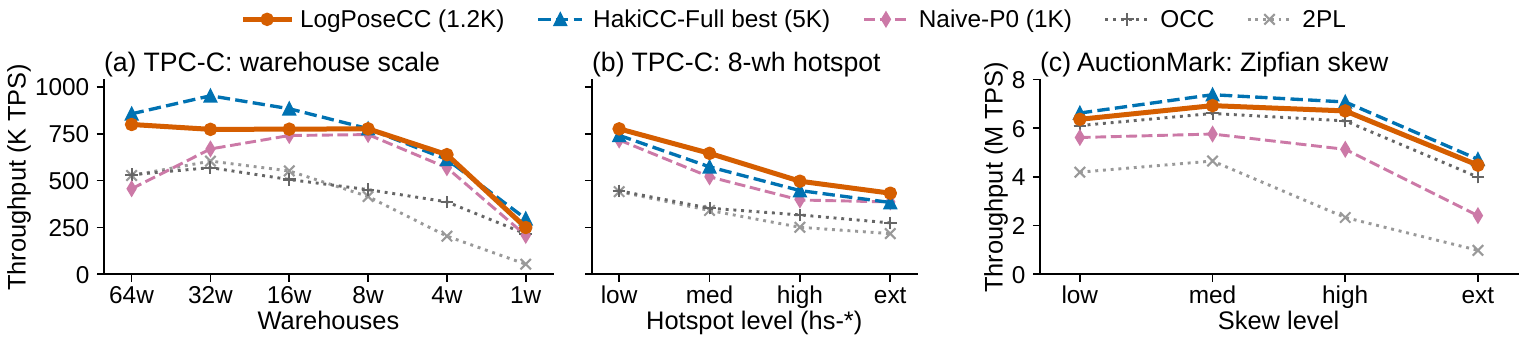}
  \caption{Final throughput ($R=5$). On TPC-C, HakiCC-Full leads at (a)~most warehouse scales, while LogPoseCC beats it by 5\%--13\% across all (b)~8-warehouse hotspots (\code{hs-*}). (c)~On AuctionMark, LogPoseCC beats OCC at every skew level, whereas Naive-P0 trails OCC.}
  \label{fig:evaluation}
\end{widefigure}

\subhead{Experimental Setup.} Experiments ran on dedicated \textbf{Pegasus} nodes (single-socket Intel Xeon Platinum 8468, 48 physical cores, single NUMA, HT disabled, 115~GiB DDR5, OpenJDK~17, \code{-{}-threads 48}). TPC-C~\cite{tpcc2007} runs 50\%/50\% NewOrder/Payment across 6 warehouse scales (\code{64w}--\code{1w}) and 4 8-warehouse hotspots (\code{hs-low}--\code{hs-ext}); AuctionMark~\cite{difallah2013oltpbench} spans 4 Zipfian skews (\code{low}--\code{extreme}). Stage~1 (\code{gemini-3.1-pro-preview}) synthesized $N = 5$ fresh protocol seeds per workload (10 total), shared across all Stage~2 methods; Stage~2 used \code{gemini-3.8-flash} (\code{reasoning\_effort="low"}, temperature 0.7). We compare \textbf{LogPoseCC} ($50 + 950$ iterations) against \textbf{HakiCC-Full} (1,000/seed), equal-budget \textbf{Uniform-240} (240/seed), zero-warmup \textbf{Naive-P0} (1,000 on top $P_0$), and built-in \textbf{OCC}~\cite{kung1981optimistic} and \textbf{2PL}~\cite{bernstein1987concurrency}, re-measured together on one node in randomized block order ($R = 5$ blocks $\times$ 10~s/scenario).

\subhead{Main Results (\textbf{Table~\ref{tab:main}}, \textbf{Fig.~\ref{fig:evaluation}}).} Compared to HakiCC-Full, LogPoseCC cuts Stage~2 iterations by \textbf{76\%} and reduces API cost and compute time by \textbf{${\sim}$74\%} (\textbf{71\%} end-to-end API cost including Stage~1). It retains \textbf{98\%} of HakiCC-Full's throughput on TPC-C (beating 4 of 5 lineages) and \textbf{95\%} on AuctionMark (\textbf{96\%} mean). On TPC-C, unified re-measurement ranked optimistic SSI-based \code{HYBRID\_SSI\_WD} first among HakiCC-Full's five $P^*$; it leads at most warehouse scales (\code{64w}--\code{16w}, \code{1w}; \textbf{Fig.~\ref{fig:evaluation}a}), whereas LogPoseCC's 2PL-based \code{CARECON\_2PL} outperforms it across all hotspots (\code{hs-low}--\code{hs-ext}; \textbf{Fig.~\ref{fig:evaluation}b}) by \textbf{5\%--13\%} (433K vs.\ 383K TPS at \code{hs-ext}). Across hotspots, \code{CARECON\_2PL} also cuts mean abort rates by $>$3$\times$ (11\% vs.\ 37\%). LogPoseCC beats \textbf{Uniform-240} by \textbf{10\%} (TPC-C) and \textbf{5\%} (AuctionMark), and \textbf{Naive-P0} by \textbf{18\%} and \textbf{29\%} (\textbf{Table~\ref{tab:main}}).

\subhead{Selection Accuracy and Full-Lifecycle Profiling Impact.} We next evaluate lineage selection on HakiCC-Full's 1,000-iteration Stage~2 trajectories; on TPC-C, \code{AWW\_OCC} held the highest in-search trajectory peak, though \code{HYBRID\_SSI\_WD} surpassed it in 10~s unified re-measurement. On these trajectories, the lineages selected by LogPoseCC at $k{=}50$ (\code{CARECON\_2PL} on TPC-C, \code{BROADCAST\_SILO} on AuctionMark) finished within \textbf{1.0\%} of the TPC-C trajectory leader and matched the AuctionMark leader (\textbf{0\%} gap; \textbf{0.5\%} mean). By contrast, the fastest-$P_0$ lineages selected at $k = 0$ by Naive-P0 finished \textbf{18\%} below those trajectory leaders on average (12\% TPC-C, 24\% AuctionMark). Isolating 6-metric against 3-metric feedback shows three gains. First, 3-metric warm-up at $k = 50$ missed AuctionMark's trajectory leader (2.6\% gap). Second, on identical seeds, 6-metric profiling reaches \textbf{up to 21\%} higher warm-up TPS at $k = 50$. Third, on the same \code{CARECON\_2PL} seed over 1,000 iterations, 6-metric evolution beats 3-metric evolution by \textbf{10\%} in final re-measurement (636K vs.\ 576K TPS), with \textbf{15\%} lower \code{committedLatencyUs} (87 vs.\ 103~$\mu$s) and lower \code{beginUs} (\textbf{14} vs.\ 17~$\mu$s).

\section{Novelty, Significance, and Future Agenda}

Whereas prior LLM-based CC synthesis~\cite{habibi2026hakicc} runs opaque, uniform-budget batch evolution under partial phase timings, LogPoseCC is the first framework and interactive workbench pairing full-lifecycle diagnostics with verification-gated candidate selection to make bottlenecks, diffs, and precedence-graph verification directly inspectable. Crucially, our findings show that the Stage~1 architecture---not prolonged Stage~2 refinement---is the primary performance lever in bespoke DBMS synthesis, positioning LogPoseCC as a \textbf{fast evaluator} that unmasks architectural potential. One Stage~1 design (${\sim}$\$1.6) plus a 50-iteration warm-up (${\sim}$\$1.8) costs just \textbf{${\sim}$\$3.4 per candidate}: within HakiCC's ${\sim}$\$210 per-application budget, even after reserving ${\sim}$\$45 to polish one winner, practitioners can synthesize and screen \textbf{${\sim}$50 distinct Stage~1 architectures ($10\times$ more than $N=5$)}. Ongoing work explores broad Stage~1 search, successive halving~\cite{li2018hyperband}, and other DBMS components.

\section*{Acknowledgment}
This paper is based on results obtained from the project ``Research and Development Project of the Enhanced Infrastructures for Post-5G Information and Communication Systems'' (JPNP20017 and JPNP25014) by the New Energy and Industrial Technology Development Organization (NEDO), and from JSPS KAKENHI (25H00446), JST CREST (JPMJCR24R4), JST CRONOS (JPMJCS26K2), SECOM Science and Technology Foundation, JST COI-NEXT SQAI (JPMJPF2221), and JST Moonshot R\&D (JPMJMS2215).

\section*{Declaration on Generative AI}
During the preparation of this work, the authors used Google Gemini, Anthropic Claude, and OpenAI GPT for manuscript polishing, peer-review simulation, demo workbench implementation, and demo video text-to-speech narration. The authors reviewed and verified all text, code, and media, and take full responsibility for the work.

\bibliographystyle{unsrtnat}
\bibliography{references}

\end{document}